\documentclass[aps,prmaterials,twocolumn,10pt,superscriptaddress]{revtex4-2}

\usepackage{amssymb,amsfonts,amsmath}
\usepackage{times}
\usepackage{graphicx}
\usepackage{color}
\usepackage{float}
\usepackage{cancel}
\usepackage{orcidlink}
\usepackage{hyperref} \hypersetup{colorlinks=true,citecolor=blue,linkcolor=blue,urlcolor=blue} % HYPERLINKS

\newlength{\figurewidth}
\newlength{\pagewidth}
\newcommand{\sVRH}{{\substack{\scalebox{0.6}{VRH}}}}
\def\AFLOW{{\small AFLOW}} % acronyms go \small
\def\DFT{{\small DFT}}
\def\AEL{{\small AEL}}
\def\PBE{{\small PBE}} 
\def\PAW{{\small PAW}} 

\def\GGA{{\small GGA}}
\def\VRH{{\small VRH}}

\def\VASP{{\small VASP}}
\def\LAMMPS{{\small LAMMPS}}
\def\CHULL{{\small CHULL}}

\def\RMSE{{\small RMSE}}
\def\RMSEs{{\small RMSE}s}

\def\MAE{{\small MAE}}

\def\MLIAP{{\small ML-IAP}} \def\MLIAPs{{\small ML-IAP}s}
\def\MTP{{\small MTP}} \def\MTPs{{\small MTP}s}
 \def\PRAPs{{\small PRAP}s}
\def\MLIP{{\small MLIP}} \def\MLIPs{{\small MLIP}s}

\def\EFS{{\small EFS}} 
 
\def\NequIPs{{\small NequIPs}} 

\def\SNAPs{{\small SNAPs}}

\def\M3GNET{{\small M3GNET}}

\DeclareMathAlphabet\mathbfcal{OMS}{cmsy}{b}{n}

\begin{document}

\makeatletter \renewcommand\frontmatter@abstractwidth{\dimexpr\textwidth\relax} \makeatother % WIDEABSTRACT

\def\BUFFALO{\footnotesize Department of Chemistry, State University of New York at Buffalo, Buffalo, NY 14260, USA}
\def\MEMS{\footnotesize Department of Mechanical Engineering and Materials Science, Duke University, Durham, NC 27708, USA}
\def\CAMD{\footnotesize Center for Extreme Materials, Duke University, Durham, NC 27708, USA}
\def\PSU{\footnotesize Department of Materials Science and Engineering, The Pennsylvania State University, University Park, PA 16802, USA}
\def\NCSU{\footnotesize Department of Materials Science and Engineering, North Carolina State University, Raleigh, NC 27695, USA}
\def\MST{\footnotesize Department of Materials Science and Engineering, Missouri University of Science and Technology, Rolla, MO 65409, USA}

\title{High-Throughput Elastic and Thermodynamic Property Prediction for Binary Alloys via Machine-Learned Moment Tensor Potentials Trained on the \AFLOW\ Database}

\author{Biswas~Rijal\,\orcidlink{0000-0003-3679-4191}}\affiliation{\BUFFALO}
\author{Josiah~Roberts\,\orcidlink{0000-0002-1359-5184}}\affiliation{\BUFFALO}
\author{Simon~Divilov\,\orcidlink{0000-0002-4185-6150}}\affiliation{\MEMS}\affiliation{\CAMD}
\author{Jon-Paul~Maria\,\orcidlink{0000-0003-3604-4761}}\affiliation{\PSU}
\author{William~G.~Fahrenholz\,\orcidlink{0000-0002-8497-0092}}\affiliation{\MST}
\author{Douglas~E.~Wolfe\,\orcidlink{0000-0002-3997-406X}}\affiliation{\PSU}
\author{Donald~W.~Brenner\,\orcidlink{0009-0009-1618-4469}}\affiliation{\NCSU}
\author{Stefano~Curtarolo\,\orcidlink{0000-0003-0570-8238}}\affiliation{\MEMS}\affiliation{\CAMD}
\author{Eva~Zurek,\orcidlink{0000-0003-0738-867X}} \email{ezurek@buffalo.edu}\affiliation{\BUFFALO}

\begin{abstract}
\noindent
Machine learned interatomic potentials (\MLIAPs) enable atomistic simulations at a fraction of the computational cost of \DFT, but developing system-specific potentials has typically required curating dedicated training data. Here, we present a high-throughput workflow that trains \MTPs\ directly from energy, force, and stress data obtained from the \AFLOW\ database. Applying this approach to 276 binary inorganic compounds spanning cubic and hexagonal structures, we trained \MTPs\ and used them to predict elastic constants, bulk and shear moduli, and Poisson's ratios, benchmarking against the \AFLOW\ Automatic Elastic Library (\AEL). The predicted bulk and shear moduli agree with \AEL\ reference values with root-mean-squared errors below 34~GPa across all crystal classes, and Pearson and Spearman correlation coefficients between 0.75 and 0.95. To assess transferability beyond mechanical properties, the trained \MTPs\ were refined via active learning and used to construct convex hulls for representative binary systems, reproducing \AFLOW\ thermodynamic stability trends with mean absolute errors in formation energy below 75~meV/atom for low energy structures. Our study provides another example of how existing \DFT\ databases can be repurposed to train \MLIAPs\ for mechanical and thermodynamic property prediction at essentially no additional computational cost, with the trained potentials made publicly available as starting points for further active or continual learning.
\end{abstract}

\maketitle
%\date{\today}

%%%%%%%%%%%%%%%%%%%%%%%%%%%INTRODUCTION%%%%%%%%%%%%%%%%%%%%%%%%%%%%%%
\section{Introduction}
Machine learned interatomic potentials (\MLIAPs ) have irrevocably changed computational materials science. They have accelerated materials discovery and atomic-scale simulations, increased the complexity of the systems that can be modelled, and extended the duration of molecular dynamics runs~\cite{zhang2025roadmap,mortazavi2024_MLrevEngMatDesg}. \MLIAPs, which predict the energies, forces and stresses (\EFS ) of atomistic systems from their coordinates, are typically trained on data obtained from density functional theory (\DFT ) simulations. Their high degree of flexibility distinguishes them from classical physics-based potentials, enabling the representation of intricate potential energy landscapes, but at the cost of requiring large amounts of training data~\cite{mortazavi2023atomisticmechanicalreview}. Luckily, nowadays such training data is abundant, as it can be obtained from various online databases including \AFLOW~\cite{curtarolo2012AFLOW}, the Materials Project~\cite{jain2013matproject}, the Open Quantum Materials Database~\cite{saal2013_OQMD}, and Alexandria~\cite{Schmidt:2024a}. Alternatively, this training data can be readily generated during the course of standard \DFT\ simulations.

\MLIAPs\ generally consist of two building blocks: descriptors and regressors. The descriptors capture the spatially invariant information, including the list of neighboring atoms and their relative spatial positions within a predefined cutoff distance. The role of the regressors is to map the relationship between the descriptors and the output properties --- such as the \EFS . For example, the Behler-Parrinello scheme employs atom-centered symmetry functions as descriptors, while the regression model is a neural network~\cite{behlerparrinello2007NN_PES}. Other well-established \MLIAPs\ include:  spectral neighbor analysis potentials (\SNAPs ) \cite{thompson2015SNAP}, Gaussian approximation potentials (GAPs) \cite{bartok2010GAP}, neural equivariant interatomic potentials (\NequIPs )~\cite{batzner2022_NequIP} and moment tensor potentials (\MTPs )~\cite{novikov2020mlipmtp,shapeev2016MTP}.

Within the burgeoning field of \MLIAPs\ two basic approaches have arisen. In the first, a training data set is curated for a particular system and employed to develop a system-specific, or bespoke, \MLIAP . This approach can provide an \MLIAP\ that yields quantum-accurate results, but typically is non-transferrable.  The second, more recent, approach has focussed on developing universal interatomic potentials, trained to predict the \EFS\ of arbitrary systems across the periodic table.  Though these universal potentials, including MACE~\cite{mace_arxiv}, M3GNet~\cite{chen2022universal}, CHGNet~\cite{deng2023chgnet}, Orb~\cite{rhodes2025orbv3}, and MatterSim~\cite{yang2024mattersim}, show much promise, their accuracy can deteriorate for configurations that are poorly represented in their training data, and their reliability for extrapolating to complex bonding environments remains uncertain~\cite{Deng:2025a}.
Active learning schemes that can be used to fine-tune these potentials have been proposed~\cite{Zhou:2025a}, and workflows for training~\cite{liu2025automated} and improving~\cite{li2025apex} \MLIAP s have been developed. 

The \MTP\ method~\cite{novikov2020mlipmtp,shapeev2016MTP}, which is central to our study, has typically been used for training system-specific \MLIAPs, often in conjunction with an active learning scheme that can detect out-of-distribution atomic configurations~\cite{MLIP1,gubaev2019mtp}. Due to their excellent model accuracy and computational efficiency~\cite{Zuo,HartNPJ}, \MTPs\ have been employed in modelling complex inorganic multi-component systems~\cite{Poul:2025a,gubaev2023performance,Liu:2024a,Srinivasan:2024a,Srinivasan:2024a,zheng2023_SROAlloyDislocation_ShyuePingOngUCSD}, within crystal structure prediction~\cite{roberts2024_MTP,podryabinkin2019mtp,gubaev2019mtp,Meziere:2025a}, and for performing lattice dynamics simulations~\cite{shapeev:2024a,belli2025efficient,lucrezi2023quantum,fields2023temperature,novikov2022mMTP_magnetic_moment}. Noteworthy for our work is their applications in calculating mechanical properties~\cite{mortazavi2023atomisticmechanicalreview}, such as the elastic constants, as well as the resulting bulk and shear moduli, and Poisson ratios, of a wide range of inorganic materials~\cite{Zuo,freund2024plasticity_elasticCons,gubaev:2021a,nayak2025accurate_mech_SiN_MTP,pandey2022,Qi:2023,Nitol:2025a}.

\begin{figure*}[t]
\centering
\includegraphics[width=\textwidth]{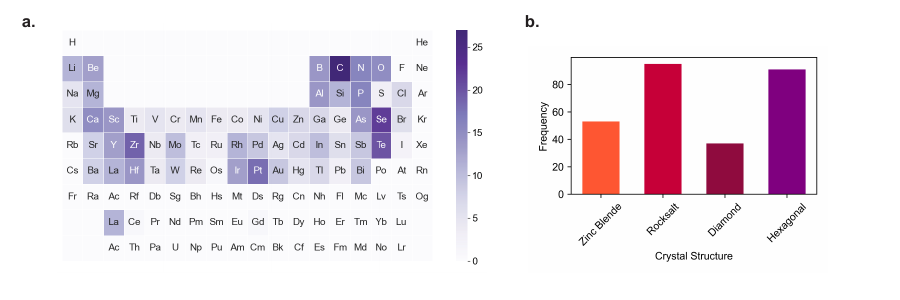}
\caption{\textbf{Training Dataset.} Elemental distribution and structural composition of the compounds for which the elastic constants were calculated, and the \MTPs\ were trained. (a) Periodic table heat map illustrating the frequency of elements present in the dataset, with higher intensity indicating greater occurrence. (b) Bar chart showing the number of compounds categorized by their respective crystal structures, highlighting the prevalence of different structural types.}
\label{fig:types}
\end{figure*}

The Automatic Elastic Library (\AEL )~\cite{Toher:2017a, deJong:2015a} is a high-throughput \DFT\ workflow, implemented within the \AFLOW\ framework, that can be used to obtain the elastic constants of  a material from stress tensors computed for a set of independent deformations of the crystal lattice.  From the elastic constants, the bulk and shear moduli can be calculated via either the Voigt or Reuss approximation, and combined to obtain the Voigt-Reuss-Hill averages, $B_{\sVRH}^\text{AEL}$ and $G_{\sVRH}^\text{AEL}$, and the resulting Poisson ratios, $\sigma^\text{AEL}$. This method was used to calculate the mechanical properties of 74 experimentally characterized systems~\cite{Toher:2017a}. Elastic properties computed with \AEL\ within \AFLOW\ were subsequently employed to develop a Property-Labeled Materials-Fragments machine learning model for predicting $B_\sVRH^\text{ML}$ and $G_\sVRH^\text{ML}$~\cite{Isayev:2017a}.

Herein, a different approach is developed and employed to calculate  the elastic properties of a subset of the binary inorganic systems studied in Ref.\ \cite{Toher:2017a}. The procedure is based upon \MLIAPs\ trained on the \EFS\ data obtained from relaxation trajectories stored in \AFLOW , in a high throughput manner.  The developed \MTPs\ were used to predict elastic constants, bulk and shear moduli, and Poisson's ratios, benchmarking against the \AEL\ data, for 276 compounds. Active learning was employed to refine the \MTPs , which were next used to construct convex hulls for representative binary systems, and the resulting thermodynamic data was compared against data found within \AFLOW-\CHULL . The trained potentials have been made publicly available for further refinement and application to specific use cases.

\section*{Results and discussion}
\subsection*{Training the Moment Tensor Potentials}
An automatic workflow to compute the elastic properties of crystalline solids via strain-stress \DFT\ calculations was presented in Ref.\ \cite{Toher:2017a}. The methodology was implemented within the \AFLOW\ framework for computational materials design \cite{curtarolo2012aflowframework,levy2010uncovering,hart2013comprehensive}, and christened the ``Automatic Elastic Library'' (\AEL ). \AEL\ evaluates the elastic constants from the stress-strain relations with stress tensor elements calculated for a set of independent normal and shear strains. The elements of the elastic tensor, $c_{ij}$, are obtained from polynomial fits to the stress–strain data for each independent strain, and are subsequently used to compute the bulk and shear moduli within the Voigt approximation. The bulk and shear moduli are also obtained via the Reuss approximation, which employs the elements of the compliance tensor, $s_{ij}$ (the inverse of the stiffness tensor). The two approximations are combined to calculate the Voigt-Reuss-Hill (\VRH ) averages~\cite{hill1952elastic}. 

This workflow was benchmarked by calculating the bulk and shear moduli, and Poisson ratios, for a set of 74 compounds that were experimentally characterized. Next, it was used to compute the thermoelastic properties of over 3500 unique systems. Comparison of the results obtained with \AEL , using the Perdew-Burke-Enzerhof Generalized-Gradient-Approximation (\PBE -\GGA ), showed that the elastic moduli -- in particular for compounds with cubic and hexagonal structures -- were in-line with experiment, agreeing to within 5-20\%. We therefore aimed to train \MTPs\ for a subset of the binary structures considered in Ref.\ \cite{Toher:2017a}, both those comprising the benchmark dataset, and those that were not part of the benchmark but are provided in the \AEL -\AFLOW\ database.  Our main goal was to employ the developed \MTPs\ to predict the bulk and shear moduli, and Poisson ratios, and later to consider their performance in predicting thermodynamic properties.
\begin{figure*}[t]
\centering
\includegraphics[width=0.9\textwidth]{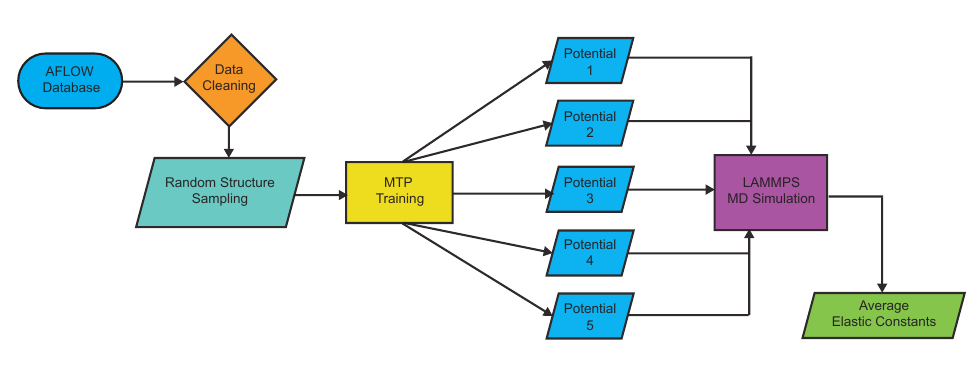}
\caption{ \textbf{MTP-LAMMPS Workflow.} Flowchart of the elastic moduli prediction using MTP trained interatomic potential and LAMMPS. The workflow involves obtaining energy, force, stress and geometric data of structures from the AFLOW database, removing spurious data points, training the potential on a random selection of data from the training set, performing LAMMPS simulations using the trained potentials, and averaging the results.}
\label{fig:train}
\end{figure*}

For each of the binary compounds considered, \AFLOW\ contains a corresponding relaxation trajectory. Furthermore, for a given pair of elements, relaxation trajectories for other crystalline lattices -- some with the same and others with different stoichiometries -- are also available within \AFLOW . The \AFLOW\ structures were generated using a combination of structure prototyping of naturally occurring compounds \cite{mehl2017_aflowdatabase,hicks2019_aflowdatabasePt2,hicks2021_aflowdatabasePt3} and structure enumeration algorithms \cite{hicks2021_aflowXtalFinder}. As an example, consider rocksalt, NaCl. In addition to its relaxation trajectory, \AFLOW\ contains trajectories for other Na-Cl compositions including: Na$_3$Cl, NaCl$_2$, NaCl$_3$, Na$_2$Cl, NaCl$_5$, Na$_4$Cl, Na$_5$Cl, Na$_4$Cl$_5$, Na$_2$Cl$_3$, Na$_{12}$Cl$_{17}$, NaCl$_4$, Na$_7$Cl, and Na$_3$Cl$_2$. 
This results in $\sim$300 relaxation trajectories for each binary composition, yielding $\sim$6,000-10,000 individual configurations that can be used for \MTP\ training.

However, the amount of data within \AFLOW\ is not homogeneous. If the total number of structures in the dataset for a given chemical composition -- including all relaxation trajectories -- was less than 500, the system was  deemed to have insufficient data for model training. As a result, only 30 compounds of the original 74 and 279 of the full set of 3500 compounds are included in our list. Figure \ref{fig:types}a presents a heat map illustrating the elemental distribution in our study. The compounds span four crystal structures -- diamond, zinc-blende, rocksalt, and hexagonal -- with their respective counts shown in Figure \ref{fig:types}b. Representative examples include diamond structures with \AFLOW\ prototype~\cite{mehl2017_aflowdatabase,hicks2019_aflowdatabasePt2,hicks2021_aflowdatabasePt3} A$\_$cF8$\_$227$\_$a (e.g.\ AgBe, CTi, and NSi); zinc-blende structures with prototype AB$\_$cF8$\_$216$\_$c$\_$a (e.g.\ AlP, BN, and GaP); rocksalt semiconductors with prototype AB$\_$cF8$\_$225$\_$a$\_$b (e.g.\ alkali halides, BaO, SrO, and PbSe); and hexagonal structures with prototype AB$\_$hP4$\_$180-194$\_$b$\_$b (e.g.\ CSi, AlLa, and BHf).

The \MLIP\ software package trains \MTPs\ and uses them to relax the geometries and minimize the energies of a wide variety of chemical systems~\cite{novikov2020mlipmtp}. The simplest form of training, basic training, employs the \EFS\ data of a set of configurations, as obtained from \DFT\ or other quantum chemical calculations, to generate an \MTP . The complexity of the \MTP\ is described by a user-selected level, a notation containing information about the number of basis functions and parameters comprising the potential. Further information about \MTPs , including their functional form, and the quantities included in the cost function are provided in Ref.\ \cite{shapeev2016MTP}. 

The workflow we employed to train the \MTPs\ for each binary combination considered is illustrated in Figure \ref{fig:train}.
The accuracy of a machine learning model depends strongly on the quantity and quality of the training data; therefore, data cleaning is essential.
The geometries and computed properties of the structures in computational databases are converged according to well-defined protocols and specific computational settings \cite{calderon2015_aflowStandard}. Though it is rare, a single configuration within a relaxation trajectory may possess extremely large energies and forces, potentially because a step in the \DFT\ self-consistent procedure did not properly converge. To remove these spurious data points from the training set, configurations with energies more than two standard deviations from the mean were discarded in our protocol. Because we are interested in predictions for chemically realistic, and therefore low energy, structures,  two additional filters were applied. First, because some of the structures within \AFLOW\ are hypothetical, unrealistic interatomic distances may be present, especially at the beginning of a relaxation trajectory.  To address this issue, we implemented a filter that calculated the distance between every atomic pair and compared it with the sum of their van der Waals (vdW) radii \cite{Boyle2011_Openbabel}.  Structures where the distance was less than the vdW threshold were discarded, removing $\sim$2-3\% of the total number of configurations per compound. Furthermore, to provide a better description of the potential energy landscapes of low-energy structures, we considered only those whose \AFLOW\ energies were within 50~meV/atom of the lowest energy configuration for a given stoichiometry, following the approach implemented in our previous study using the \PRAPs\ (Plan for Robust and Accurate Potentials) package~\cite{roberts2024_MTP,Zurek:2025j}. 

Once the \AFLOW\ relaxation trajectories were filtered and unphysical or high-energy structures were removed from the dataset, 1,000 structures were chosen randomly from the trajectories so their \EFS\ could be used for training an \MTP\ of level 16.  For comparison, a previous study found that training sets containing 523 and 383 configurations, whose structures were chosen using an active learning scheme designed to detect extrapolative geometries~\cite{MLIP1}, were required to develop \MTPs\ of level 16 for the Cu-Pd and Co-Nb-V system, respectively~\cite{gubaev2019mtp}.  For an \MTP\ of level 20, which has a larger number of free parameters, an optimally chosen training set of 2393 configurations  was required for the Al-Ni-Ti system~\cite{gubaev2019mtp}. 

To reduce errors from random initialization, we trained five potentials in `basic' mode, where distinct, randomly chosen configurations are used to make the training set (Figure \ref{fig:train}). The training errors for the interatomic potentials evaluated across four crystal structure groups -- diamond, rocksalt, zinc-blende and hexagonal -- were generally uniform (Supplementary Tables 6-9), indicating the \MTPs\ were trained consistently regardless of the crystal structure. In rare cases extreme outliers were detected (as described in the following section), and removed.  We averaged the root-mean-squared-errors,  \RMSEs,  over all five trained potentials for each compound, and then for all compounds comprising each crystal class, resulting in energy \RMSEs\ ranging from 31 to 35~meV/atom. The force \RMSEs\ ranged from 116 to 163~meV/\AA{}, with diamond structures showing the lowest errors and zinc-blende structures the highest. The stress \RMSEs\ ranged from 1.03 to 1.38~GPa, with diamond again showing the lowest and hexagonal the highest errors.  After training, the structures were relaxed using the trained potentials. The predicted lattice constants (calculated by taking an average of the results obtained with the five potentials after removing outliers) had \RMSEs\ under 0.1 \AA\ for all cubic structures. In hexagonal systems, the \RMSEs\ for the $a$ lattice constant fell below 0.1 \AA, whereas the $c$ lattice constants exhibited higher \RMSEs\ of approximately 0.2 \AA\ (Supplementary Tables 1-4).  Given these promising results, we proceeded to investigate the predictive power of the developed \MTPs\ for elastic properties.

\subsection*{Elastic Constant Calculations}
As illustrated schematically in the workflow shown in Figure \ref{fig:train}, each of the five generated \MTPs\ was employed to calculate the elastic tensor components, the $B_{\sVRH}^\text{MTP}$ and $G_{\sVRH}^\text{MTP}$, and the resulting Poisson ratios, $\sigma^\text{MTP}$. In most cases, the bulk and shear moduli obtained with each potential differed by less than three times the interquartile range. However, 6\% of the predictions corresponded to extreme outliers falling outside this range; these were subsequently omitted from the averages reported here (the same protocol was employed to determine outliers in the lattice and elastic constant predictions). We attribute these outliers to initialization of the \MTPs\ during training. The average of the \MTP -predicted values obtained are compared against the \AFLOW\ data in Supplementary Tables 1-4, while Supplementary Table 5 provides the absolute value of the percent error for the elastic tensor components for each compound averaged over all of the systems comprising a particular crystal class. 

For compounds with diamond structure types, the errors in the elastic constants were the smallest, falling between 15-22\%, with $c_{11}< c_{44}\approx c_{12}$. For the other cubic crystal types, zinc blende and rocksalt, the errors were somewhat larger with the averages for $c_{11}$ being 24\% and 19\%, while the $c_{12}$ average error was calculated to be 29\% and 33\%, respectively. It is well-known that \MLIAPs\ struggle in $c_{44}$ predictions because of training data bias, and the small energy changes associated with shear distortions~\cite{pandey2022}. Our data is no exception with errors of 40\% and 45\% for zinc blende and rocksalt, respectively. Since the bulk modulus does not depend upon $c_{44}$ in the cubic systems, we expect it should be reasonably well predicted by the trained \MLIAPs . On the other hand, the larger errors in the predicted $c_{44}$ for the zinc blende and rocksalt structures suggest the trained \MTPs\ could potentially struggle with predicting their shear moduli.  For the hexagonal systems the errors were similar to the zinc blende  and rocksalt structures, but the error associated with $c_{33}$ was significantly larger, at 62\%, which is also not unexpected due to the dependence of this parameter on directional long-range interactions along the hexagonal axis, which may be difficult to capture with a generic training set.  These results suggests that both the \MTP\ predicted bulk and shear moduli for the hexagonal systems may have a larger error than predictions for the cubic class. 

In a benchmark study of different \MLIAPs , the errors computed for various elemental systems (see Table~2 in Ref.\ \cite{Zuo}) for $c_{11}$, $c_{12}$, and $c_{44}$ are all below 10\%, with $c_{12}$ and $c_{44}$ exhibiting larger errors than $c_{11}$. Our results follow the same trend, though with larger absolute errors, which is consistent with the added complexity of binary compounds compared to the single-element systems considered by Zuo et al.~\cite{Zuo}. Pandey et al.~\cite{pandey2022} report significantly lower errors, likely because their training structures were generated specifically for each system; however, the same pattern, lower error in $c_{11}$ relative to $c_{12}$ and $c_{44}$, is observed there as well.
\begin{figure*}[t]
\centering
\includegraphics[width=\textwidth]{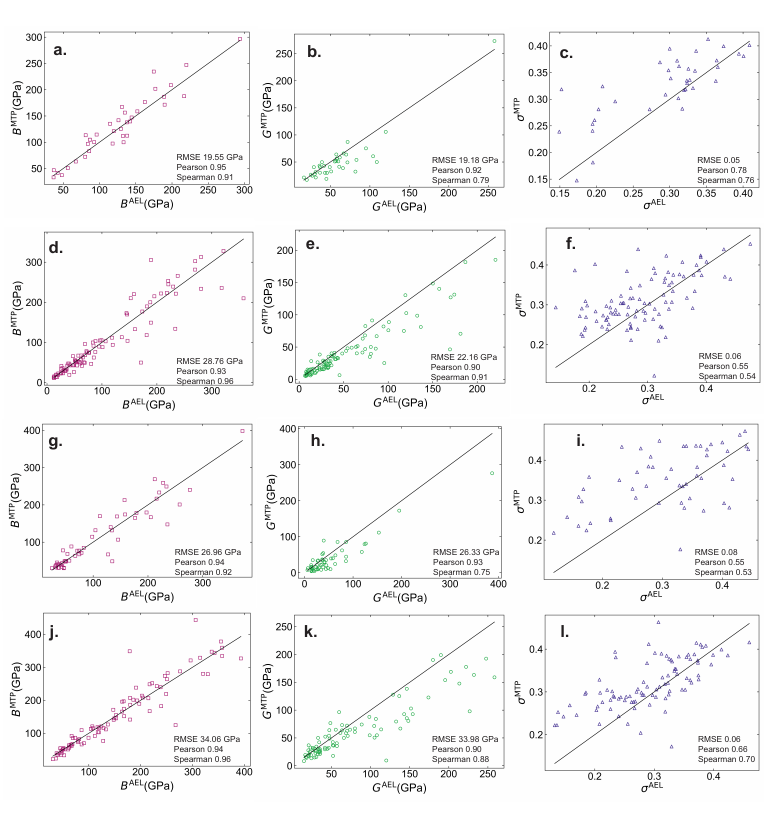}
\caption{\textbf{\DFT\ and \MTP\ Computed Elastic Properties.} Comparison of \MTP -predicted and \AEL -calculated bulk modulus ($B_{\sVRH}$), shear modulus ($G_{\sVRH}$) and Poisson's ratio ($\sigma_{\sVRH}$) for different crystal structures. (a-c) Correspond to diamond, (d-f) to rock salt, (g-i) to zinc blende and (j-l) to hexagonal structures, respectively.}
\label{fig:moduli}
\end{figure*}

Figure \ref{fig:moduli} compares the results of the \MTP -predicted and \AEL -calculated bulk and shear moduli and Poisson ratios of all of the compounds considered in the four crystal structure types. In-line with our expectations, the \RMSEs\ computed for the bulk moduli of the diamond structures were the smallest, 19.6~GPa, those of zinc blende and rocksalt were slightly higher, 27.0 and 28.8~GPa, while the hexagonal class had the highest \RMSE\ of 34.1~GPa. Contrary to our expectations, the \RMSEs\ for the shear moduli were somewhat smaller than for the bulk moduli (19.2, 26.3, 22.2 and 34.0~GPa, respectively), despite the larger errors in the predicted $c_{44}$. In a previous study a Property-Labeled Materials-Fragments (PLMF) model was trained on \AFLOW , resulting in errors of $\sim$21~GPa for $B_{\sVRH}^\text{ML}$ and $\sim$19~GPa for $G_{\sVRH}^\text{ML}$ on a test set of 770 compounds not part of the original training set~\cite{Isayev:2017a}. While for the diamond structures the errors we obtain here are similar, the errors for the other crystal classes are somewhat larger than those associated with the PLMF model .

For cubic structures, the sensitivity of the shear modulus to errors in $c_{44}$ depends on the magnitude of the tetragonal shear stiffness, $(c_{11}-c_{12})/2$, relative to that of $c_{44}$. Consequently, errors in $c_{44}$ have a smaller impact on the shear modulus when $c_{11}-c_{12}$ is large. In our work, the \RMSEs\ in the predicted $B_{\sVRH}^\text{MTP}$ and $G_{\sVRH}^\text{MTP}$ were similar despite the larger errors in the predicted $c_{44}$. For the hexagonal structures, the  effect of the large errors in $c_{33}$ on the shear modulus is minimal; a 60\% error in  $c_{33}$ propagated to only a 6\% error in $G_{\sVRH}$, as $c_{33}$ is only one of several elastic constants entering the Voigt-Reuss-Hill shear modulus. 

The Poisson ratio is given by $\sigma = (3B_{\mathrm{VRH}} - 2G_{\mathrm{VRH}}) /  (6B_{\mathrm{VRH}} + 2G_{\mathrm{VRH}})$. Unlike a simple ratio where errors in a 
shared quantity may partially cancel, here $B$ and $G$ enter the numerator and denominator with  different coefficients and opposite signs, making the Poisson ratio more sensitive to errors in these quantities. 
Specifically, an error $\delta B$ shifts the numerator by $3\delta B$ but the  denominator by $6\delta B$, while an error $\delta G$ shifts the numerator by 
$-2\delta G$ and the denominator by $+2\delta G$. Consequently, even modest errors in $B$ and  $G$ can produce comparatively large errors in $\sigma$. Indeed Figure \ref{fig:moduli} confirms these expectations, with \RMSEs\ in $\sigma^\text{MTP}$ ranging from 0.05-0.08 (with the reference values spanning a range of 0.12-0.47).

We also evaluated the Spearman and Pearson correlation coefficients (Figure \ref{fig:moduli}). The Pearson coefficient measures the strength of the linear relationship between the two variables, while the Spearman coefficient measures  the strength of their monotonic relationship based on their ranks.  The predicted bulk and shear moduli exhibit strong correlations with the reference values, with Pearson and Spearman coefficients ranging from 0.90 to 0.95 and from 0.75 to 0.96, respectively. In contrast, the Poisson ratio exhibits somewhat lower, but still substantial correlations, with both coefficients ranging from $\sim$0.55 to $\sim$0.75. 

Unlike other studies where bespoke \MTPs\ were developed and applied to predict mechanical properties (e.g.\ Refs.\ \cite{pandey2022,nayak2025accurate_mech_SiN_MTP,freund2024plasticity_elasticCons}), the \MTPs\ presented here were obtained without performing a single \DFT\ calculation, instead solely relying on data found within \AFLOW\ for training. The trained parameters, provided in downloadable 25~kB files,  could be further tailored for particular systems with \MLIPs\ active learning scheme where the D-optimality criterion is used to calculate the extrapolation grade of a structure, identifying ones to be added to the training set~\cite{gubaev2019mtp,MLIP1}. Alternatively, the \MTPs\ could be further improved by adding configurations from molecular dynamics trajectories on select structures or curated data sets to the training set. 

%\subsection{Validation}
\begin{figure*}[t]
\centering
\includegraphics[width=\textwidth]{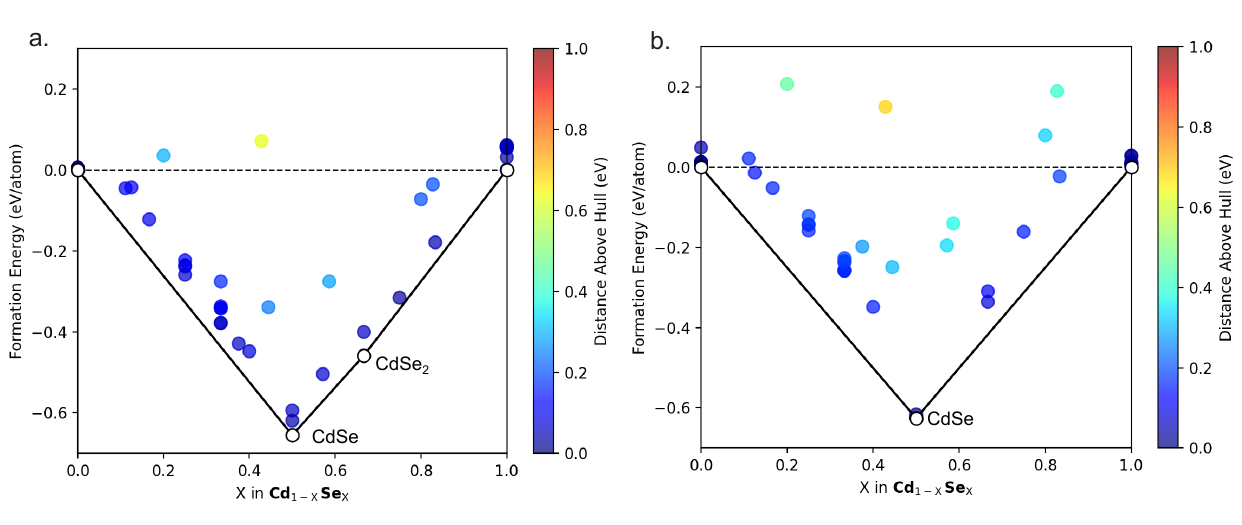}
\caption{\textbf{\MTP\ and \AFLOW\ formation energies and convex hulls.} Comparison of the Cd–Se convex hull constructed from (a) \MTP\ predictions and (b) \AFLOW\ reference data. The \MTP\ convex hull was obtained by relaxing all structures using the active learning-trained potential. \MTP\ predicts both CdSe and CdSe$_2$ as stable phases on the hull, whereas \AFLOW\ identifies CdSe as the stable composition.}
\label{fig:convex_hull}
\end{figure*}

\subsection*{Thermodynamic Properties}
To assess the transferability of the trained \MTPs\ beyond elastic properties, we used them to predict the convex hulls of select binary systems, one from each crystal class, as determined by the structure that is among one of the lowest points on the \AFLOW\ convex hull. Structures were downloaded from the \AFLOW -\CHULL\ application~\cite{Oses:2018a}; very high and very low energy systems, as well as those with unphysical distances, were filtered out, as described above in the section on model training. The remaining structures were relaxed with the \MTPs\ that had the lowest error for predicting the lattice constants.  Because these \MTPs\ were developed using basic training (Figure~\ref{fig:train}), our initial predictions exhibited large energy errors (Supplementary Table 10).  To improve the \EFS\ predictions, we retrained the \MTPs\ using active learning. In this step the relaxation set consisted of the full training set used to develop the basic-trained potentials, but excluding configurations that were employed within the basic training. On average fewer than 80 \DFT\ calculations were required per binary system during the active learning step. The new potential was subsequently employed to relax the \AFLOW -\CHULL\ structures.  In addition to analyzing the errors (\RMSE\ and \MAE ) for these two potentials across the full  \AFLOW -\CHULL\ dataset, we calculated the errors for only the low energy structures, defined as those whose energies were within 50~meV/atom of the most stable structure for a given stoichiometry. In what follows, we discuss the results and errors for this low energy set, unless otherwise noted.

Figure~\ref{fig:convex_hull} compares the \MTP-predicted convex hull for the Cd-Se system (used to represent the hexagonal class) with the data found in the online version of \AFLOW . The \MTP\ correctly identifies $F\bar{4}3m$ CdSe  as being the lowest point on the convex hull, in agreement with \AFLOW . It's \MTP-computed formation energy, -0.655~eV/atom, is in-line with the \AFLOW\ results, -0.626eV/atom. However, the \MTP\ also predicts $Pnnm$ CdSe$_2$  to be thermodynamically stable. \AFLOW\ identifies this same CdSe$_2$ phase as lying 81~meV/atom above the hull. The \MAE\ between the \MTP -predicted and \AFLOW\ formation energies was 60~meV/atom for the \MTP\ developed using active learning, as compared to 28~meV/atom for the the basic trained potential. To make these comparisons, we did not reoptimize the \AFLOW\ structures using more stringent convergence criteria, which may affect their energies slightly.

We performed analogous analyses for three additional systems (Supplementary Figures 3-5). For Ge-Te in the rocksalt structure class, \MTP\ predicts $R\bar{3}m$ GeTe and  $Fdd2$ Ge$_2$Te$_3$ to lie on the hull, while only GeTe falls on the \AFLOW\ hull, and Ge$_2$Te$_3$ lies 59~meV/atom above the hull. The \MTP-computed formation energy of GeTe, -0.122~eV/atom, was in good agreement with the \AFLOW\ formation energy of -0.093~eV/atom. The \MAE\ between the \MTP\ and \AFLOW\ formation energies for the Ge-Te system was 43~meV/atom calculated across 128 structures relaxed with the active-learned \MTP. The active learning lowered the \MAE\ significantly from 145~meV/atom for the basic trained \MTP.

For the Te-Zn system in the zinc-blende structure class, the \MTP\ places $F\bar{4}3m$ TeZn on the hull with a formation energy of -0.30~eV/atom, as compared with an \AFLOW\ formation energy of -0.47~eV/atom. Reoptimization of the \AFLOW\ structure with \VASP\ results in a formation 
energy of -0.46~eV/atom. However, further investigation reveals significant differences between the \VASP\ and \AFLOW\ energies of the reoptimized elemental Zn and TeZn structures, indicating that the apparent agreement in formation energies arises from error cancellation. Across the 88 structures relaxed with the active-learned \MTP, the \MAE\ relative to \AFLOW\ formation energies is 46~meV/atom, decreasing to 36~meV/atom when TeZn is excluded. For comparison, the basic-trained \MTP\ has an \MAE\ of 67~meV/atom. Thus, for this set of structures, the active-learned \MTP\ exhibits closer agreement with the \AFLOW\ formation energies, although the magnitude of the difference is influenced by the TeZn outlier and should be interpreted in the context of the underlying reference-energy differences.

For C-Ti in the diamond structure class, the \MTP\ predicts $Fm\bar{3}m$ CTi, $C2/m$ C$_5$Ti$_6$, $R\bar{3}m$ C$_2$Ti$_3$ and $Fd\bar{3}m$ CTi$_2$ to comprise the hull, while \AFLOW\ additionally includes $R\bar{3}m$ C$_5$Ti$_8$. The \MTP\ places C$_5$Ti$_8$ only 5~meV/atom above the hull while \AFLOW\ places C$_2$Ti$_3$ 32~meV/atom above the hull. The \MAE\ between the \MTP-predicted and \AFLOW\ formation energies for the C-Ti system was 119~meV/atom calculated across 83 structures relaxed with the active-learned \MTP , as compared to 246~meV/atom for the potential developed using basic training. Overall, the \MTP-predicted convex hulls show good agreement with the \AFLOW\ data across all four systems examined; the agreement could potentially be improved further by invoking active learning during the relaxation of the \AFLOW -\CHULL\ structures. 

\section*{Discussion}
An automated workflow was developed to train system-specific machine learned interatomic potentials of the moment tensor potential (\MTP )  flavor. \MTPs\ were trained for 276 binary inorganic compounds spanning four crystal structure types --- diamond, zinc-blende, rocksalt, and hexagonal --- using energy, force and stress data obtained from relaxation trajectories in the \AFLOW\ database, without performing a single density functional theory (\DFT ) calculation.  Five potentials were trained per compound using basic training with randomly selected configurations, and their predictions were averaged to obtain the final elastic constants. The bulk and shear moduli were predicted with root-mean-squared-errors below 29~GPa for cubic structures and around 34~GPa for hexagonal structures, with Pearson and Spearman correlation coefficients between 0.75 and 0.95. 

Furthermore, the \MTPs\ that gave the best predictions for the elastic constants were employed to relax the structures found within \AFLOW -\CHULL\ for representative binary systems across all four crystal classes. In this step the basic trained potentials were improved using active learning on data comprising the initial training set.  The convex hull obtained with the basic-trained and active-learned \MTP s agreed well with the \AFLOW -\CHULL\ data,  with \MAE s for the low energy systems falling between 43-119~meV/atom for the potential developed using active learning.

\section*{Methods}
\subsection*{Computational Details}
Atomistic calculations were performed using the Large-scale Atomic/Molecular Massively Parallel Simulator (\LAMMPS ) package \cite{LAMMPS,plimpton1995fast}. Prior to the elastic constant calculation, each structure was fully relaxed under anisotropic stress conditions to zero pressure, with atomic positions converged to a force tolerance of $10^{-10}$~eV/\AA. The elastic stiffness tensor was computed using the finite difference stress-strain method with a strain magnitude of $10^{-6}$ and a force tolerance of $10^{-10}$~eV/\AA. The bulk modulus, shear modulus, and Poisson ratio were obtained from the elastic constants using the Voigt–Reuss–Hill averaging scheme~\cite{deJong:2015a}, and the final reported values represent the average over the five trained potentials after removal of outliers as described in the manuscript.

The \MLIP\ package~\cite{novikov2020mlipmtp} was employed to generate an \MTP\ of level 16, along with the standard eight radial basis functions, using basic training, with a relaxation-iteration limit of 3000 and cutoff distances of $1.1~\text{\AA}< x \leq 5~\text{\AA}$.  The structures used for training were chosen by filtering the full data set based upon interatomic distances and energies, as described in the manuscript. During the \MTP\ training procedure we used standard weights for energies and forces, $w_\text{E}=1$ and $w_\text{F}=0.01$, respectively, but increased the weight of the stress by a factor of 10 to $w_\text{S}=0.01$. Structures from the \AFLOW\ database comprised the full relaxation set employed  to re-train the \MTP\  that gave the best predictions for the elastic constants, via active learning using the standard weights for the energies, forces and stresses. During the active learning, \MLIP\ was employed to relax each configuration using an \MTP\ of level 16 with a relaxation-iteration limit of 1000, and an extrapolation grade of 2 $<$ $\gamma$ $\leq$ 10. Active learning was declared to be converged when no new structures were considered for addition to the training set.

The \DFT\ calculations were performed using the Vienna ab-initio Simulation Package (\VASP ) version 6.3.0~\cite{VASP} with the Perdew, Burke, Ernzerhof (\PBE ) gradient-corrected exchange and correlation functional~\cite{PBE} and the projector augmented wave (\PAW ) method~\cite{PAW}. The \PAW\ potentials were selected following the standard \VASP\ recommendations. During the active learning procedure, the \VASP\ calculations were performed using $\Gamma$-centered $10\times10\times10$ $k$-meshes, along with an energy cutoff of 400~eV.  \\ 
%%%%%%%%%%%%%%%%%%%%%%%%%%%%%%%%%%%%%%%%%%%%%%%%%%%%%%%%%%%%%%%%%%%%%%%%%

%\noindent{\bf Code Availability.}
%The code may be obtained from the corresponding authors upon reasonable request. \edit{did you write any code that could be shared with people?\BRedit{I wrote snippets of code that I have put together that can be shared.}} \\

\noindent\textbf{Data Availability}
The datasets generated during and/or analyzed during the current study are summarized in the Supplementary Information and the trained \MTPs\ can be obtained from Zenodo (doi:10.5281/zenodo.23208834). \\

\noindent\textbf{Acknowledgements}
The authors would like to gratefully acknowledge the DoD SPICES MURI sponsored by the Office of Naval Research (Naval Research contract N00014-21-1-2515) for their financial support of this work. Calculations were performed at the Center for Computational Research at SUNY Buffalo (http://hdl.handle.net/10477/79221).  \\ 

\noindent\textbf{Author Contributions}
E.Z. and S.C. conceived the research and supervised the study. B.R.\ developed the method and performed the calculations and analysis. B.R.\ wrote the manuscript, which was edited by E.Z. All authors (J.R., B.R., S.D., J-P.M., W.G.F., D.E.W., D.W.B., S.C., and E.Z.) participated in discussing the results, and commented on the manuscript. \\

\noindent\textbf{Competing Interests:} The authors declare no competing interests. \\

%\noindent\textbf{Additional Information}:  \textbf{Supplementary information} The online version contains supplementary material available at 

\bibliography{bibliography}
\end{document}